%% file: icip2026.tex
\documentclass{article}
\usepackage{spconf,amsmath,amssymb,graphicx,hyperref,bm,standalone,tikz,subcaption,pgfplots}
\usetikzlibrary{calc, trees, positioning, arrows, shapes, shapes.geometric, fit, backgrounds, patterns}
\pgfplotsset{compat=1.17}

\def\L{{\cal L}}
\def\N{{\cal N}}

\title{Task-Adaptive Local Rate Control for Neural Video Coding for Machines}
\name{Marc Windsheimer, Simon Deniffel, and Andr\'e Kaup\thanks{The authors gratefully acknowledge that this work has been funded by the Deutsche Forschungsgemeinschaft (DFG, German Research Foundation) under project number 426084215.}\thanks{The authors gratefully acknowledge the scientific support and HPC resources provided by the Erlangen National High Performance Computing Center (NHR@FAU) of the Friedrich-Alexander-Universität Erlangen-Nürnberg (FAU). The hardware is funded by the German Research Foundation (DFG).}}
\address{\textit{Chair of Multimedia Communications and Signal Processing}\\\textit{Friedrich-Alexander-Universität Erlangen-Nürnberg}\\Cauerstr. 7, 91058 Erlangen, Germany\\\{marc.windsheimer, simon.deniffel, andre.kaup\}@fau.de}

\begin{document}
%
\maketitle
\begin{abstract}
Offloading resource-intensive computer vision tasks from edge devices to remote servers has become a viable approach to meet constrained energy and computation budgets.
Due to the large size of raw visual data, lossy compression is inevitable for transmission, leading to compression artefacts, which can impact the performance of machine analysis tasks.
Task-optimized compression has surpassed existing coding standards, which are optimized for human perception.
However, the vast and continuously increasing number of analysis tasks and algorithms makes it impossible to deploy dedicated task-optimized solutions.
In this paper, we introduce a task-optimized local rate allocation method for neural video compression.
Our method produces a task- and content-dependent quality map on the encoder side of a task-independent compression network to distribute the rate towards the task-relevant regions in the video frames.
The method achieves average rate savings of 57~\% for instance segmentation and about 30~\% for semantic segmentation.
Code and model checkpoints are available at \url{https://github.com/FAU-LMS/LRC-DHVC}.
\end{abstract}
\section{Introduction}
\label{sec:intro}
Video data accounts to the largest share of global internet traffic \cite{sandvine2023}.
Among this, machine-to-machine (M2M) video communication is a fast growing contributor.
A key reason for this growth is the success of neural networks for image and video analysis.
IoT camera devices, e.g. for traffic monitoring, robotics, and industrial automation, transmit their captured visual data to remote servers, where the computation- and energy-intensive analysis is performed.
In the absence of dedicated coding standards for M2M video communications, existing transform-based image and video coding standards, like JPEG~\cite{wallace1992} or HEVC~\cite{sullivan2012} are used.
These, however, are optimized for the perception characteristics of the human visual system and while the introduced coding artefacts might have acceptable impact on subjective quality, they can severely degrade the analysis capability of neural networks \cite{johnston2018}.

Standardization efforts for video coding for machines (VCM) \cite{zhang2019} have the goal to develop a dedicated coding standard for visual data in M2M scenarios.
Research directions include feature compression \cite{choi2018}, scalable human and machine coding \cite{shindo2024}, or task-optimized neural video compression (NVC) \cite{yang2024}.
Advances in neural compression have become especially useful for VCM, since it allows a joint optimization of task performance and rate reduction.
Due to the large quantity of analysis tasks, however, it is infeasible to develop and standardize dedicated task-optimized coding standards.
Ideally, a coding standard for VCM can be applied on all kinds of tasks, but is able to adapt to the specific tasks and content without the need of being retrained.
In this paper, we propose a task-adaptive local rate control to optimize the compression performance of a task-agnostic neural video compression network for certain VCM tasks.

\section{Related Work}
\label{sec:related}
\subsection{Rate Control in Neural Image and Video Compression}
\begin{figure*}[t]
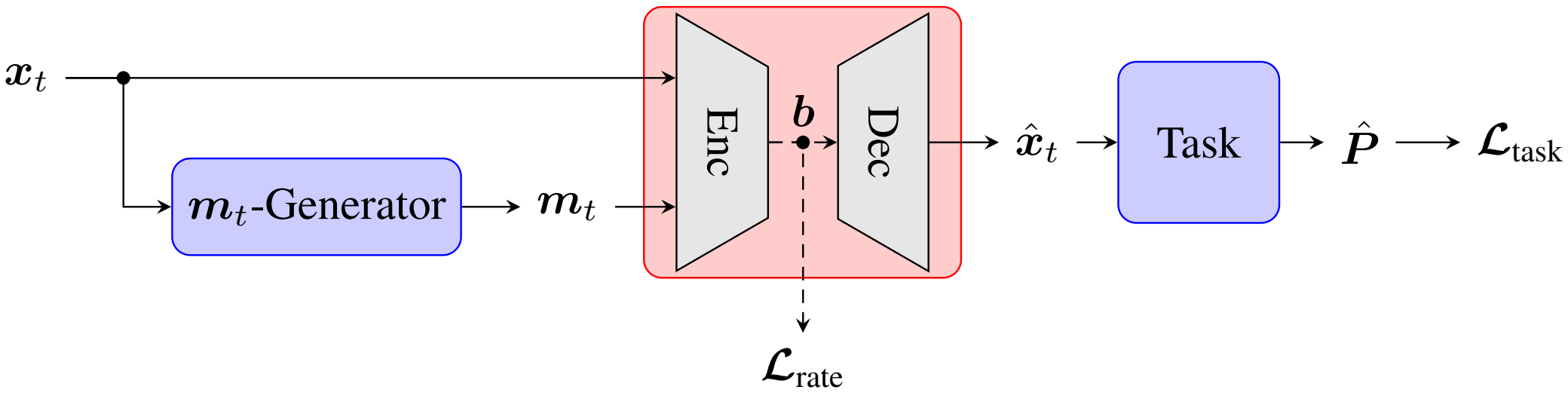

	\centering
	\includestandalone[scale=1.13]{img/lrc_dhvc}
	\caption{Proposed structure for task-adaptive local rate control. The compression network remains task-agnostic, while both, the quality map generator and the task network are task-specific.}
	\label{fig:lrc_dhvc}
\end{figure*}
\begin{figure}[t]
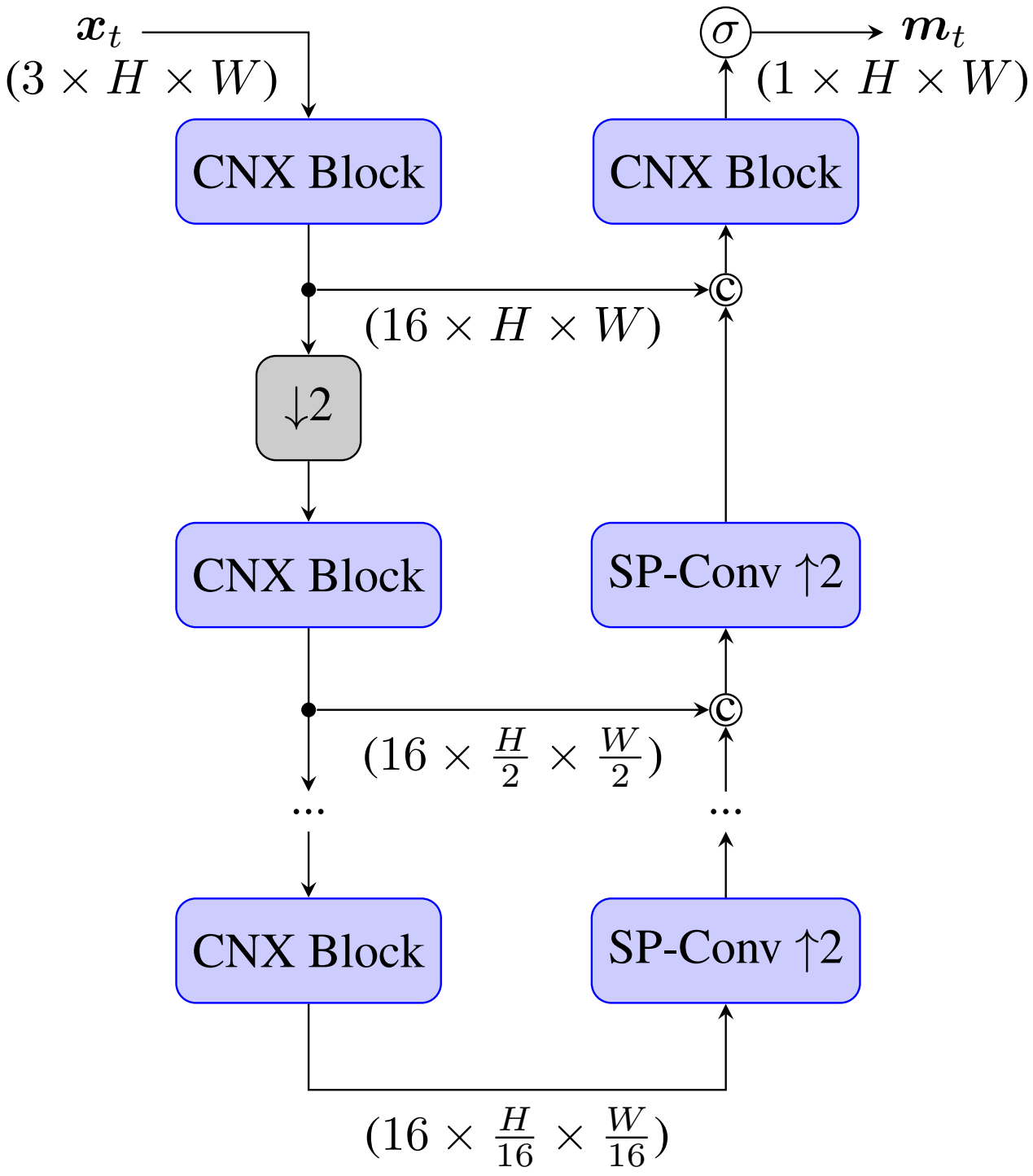

	\centering
	\includestandalone[scale=1.13]{img/masker}
	\caption{Architecture of task-adaptive quality map generator. The full network applies four down- and upsampling steps. To achieve an expressive and lightweight transform, \mbox{ConvNeXt} (CNX)~\cite{liu2022} blocks and subpixel convolutions~\cite{shi2016} are used, while the intermediary channel dimension is limited to 16. The sigmoid activation $\sigma$ ensures quality map values of \mbox{$\bm{m}_t \in \lbrack0, 1\rbrack$}.}
	\label{fig:masker}
\end{figure}
Key principle of lossy compression is the trade-off between coding distortion and transmission rate.
Since both objectives oppose each other, there does not exist a general optimal solution along the trade-off bound.
Many neural image and video compression networks, however, are trained with fixed hyperparameter values, which determine the trade-off between bit rate and visual quality~\cite{sheng2023}.
In order to obtain a set of rate points, multiple distinct networks have to be trained.

With rate control mechanisms, a single learned compression network can produce various rate-distortion trade-offs.
The vast majority of variable rate neural compression methods perform global or frame-level rate control.
There, the quality parameter can be controlled, but is consisted for either the whole sequence or for one frame.
This value is either an input parameter, which has to be defined during inference \cite{yin2022,iwai2024}, or is derived from rate control networks, which map a set target bitrate into the domain of the hyperparameter.
In \cite{li2022}, the quality parameter is gradually updated to approach a target bit rate avoiding sudden changes which could harm the internal statistics in the compression network.
Xue \textit{et al.}~\cite{xue2024} use an exponential rate model and fit the hyperparameter to match estimated rate and target rate.
Neural estimators are used in \cite{zhang2024} to assign different trade-off parameters for each frame inside one mini group of pictures (miniGoP).
Liao \textit{et al.}~\cite{liao2024} estimate initial quality parameters for one group of pictures (GoP) with respect to a target bit rate and update the parameters after each encoded frame to converge to the desired target bit rate.
A dynamic NVC using a slimmable autoencoder is applied in \cite{zhang2025}.
The routing through the network is optimized to match actial bit rate and target bit rate.

In all these methods, the rate-distortion trade-off is the same for all spatial regions in the images or video frames.
This approach is reasonable for classical video coding for human viewers, where the goal is to minimize visible coding artefacts and achieve high perceptual quality.
Certain domains, however, can benefit from locally-varying rate-quality trade-offs.

One exceptionally prominent domain where this can be applied is VCM.
There exist many cases, where certain spatial areas contribute more or exclusively to the overall task performance, while others contribute less or not at all.
In contrast to global or frame-level rate control, locally-varying rate control is not widely explored.
In \cite{wu2024}, multiple compression networks are trained for distinct rate points.
During inference, the video is blockwise partitioned and each block is independently compressed with one of the trained compression models.
The selection process of the compression network is performed by calculating the ratio of region-of-interest (ROI) pixels in a binary ROI map for the respective block.
MR-MD-SSF~\cite{fathima2023} also applies a binary ROI map.
However, instead of splitting the frame into blocks, one of two rate-quality trade-offs are learned depending on the pixel-wise quality map.
A continuous and pixel-wise quality map is first applied in neural image compression by Song \textit{et al.}~\cite{song2021}.
With LRC-DHVC~\cite{windsheimer2026}, this approach has been extended towards neural video compression.

\subsection{Task-Adaptive Rate Allocation}
Video compression methods with the ability to control local rate allocation can be beneficial for VCM scenarios.
In order to successfully apply the rate control feature, it has to be dependent, on the task at hand as well as on the video content.
In \cite{fischer2020}, a feature-based distortion metric is applied within a classic hybrid video codec to perform blockbased rate-distortion optimization (RDO).
For this, intermediary features within the task network are compared for, both, the original and compressed block.
Using the feature loss, however, only approximates the optimization towards the respective task and while simple to derive, it does not fully capture the task-dependent saliency of areas in the video.
This is because high distortions in the feature space can be tolerated in case of non-informative regions.
Lee \textit{et al.}~\cite{lee2023} extract machine attention and assign lower quantization parameters (QPs) to the derived salient areas.
For neural VCM, so far, there exist only compression networks specifically optimized for a single task or a set of predefined tasks \cite{choi2022,sheng2024}.
While these networks can implicitly learn content-dependent rate allocation for the tasks used during training, they fail to generalize to unseen tasks and different task networks.

\section{Local Rate Control in Neural Video Compression}
\label{sec:lrc}
Our method is based on LRC-DHVC~\cite{windsheimer2026}, which enables an autoencoder-based compression network to allocate rate based on a passed quality map.
For the usage in the VCM domain, we perform certain adjustments.

First, instead of a Gaussian probability model, we apply a Delta-Gaussian-Mixture model~\cite{shindo2025}, where the probability of the latent symbols is defined by:
\begin{equation}
	p_{\hat{\bm{y}}} = \bm{\omega}\N(\bm{\mu}, \bm{\sigma}^2) + (1-\bm{\omega})\delta(\bm{\mu})\text{.}
\end{equation}
The Delta component in the probability model is especially suitable for unimportant regions, since it increases the probability for the predicted mean.
The newly introduced parameter $\bm{\omega}\in \lbrack0, 1\rbrack$ weighs between the Gaussian and the Delta distribution, both centered around the predicted mean $\bm{\mu}$.
For less important image regions, it can be sufficient to transmit the predicted mean.
With $\bm{\omega}$-values close to zero, the probability of the mean symbol is high, leading to less bits assigned to the respective latent symbol.

Second, we modify the range of values in the Lambda map.
In the original LRC-DHVC the Lambda map was derived by 
\begin{equation}
	\bm{\Lambda}_t = \alpha \cdot e^{\beta \cdot \bm{m}_t}\text{,}
	\label{eq:lambda}
\end{equation}
with $\alpha = 0.001$ and $\beta = 6$ \cite{windsheimer2026}.
With the quality map limited to \mbox{$\bm{m}_t \in \lbrack 0, 1\rbrack$}, the values in the Lambda domain can not go below $\bm{\Lambda}_{\text{min}} = 0.001$.
To allow even lower local bit rates for non-salient regions, we modify (\ref{eq:lambda}) to
\begin{equation}
	\bm{\Lambda}_t = \text{max}(\alpha \cdot e^{\beta \cdot \bm{m}_t} - \gamma, 0)\text{,}
\end{equation}
with $\alpha = 0.001$, $\beta = 6$, and $\gamma=0.002$.
Essentially, this leads to $\bm{\Lambda}=0$ for $\bm{m}_t \lessapprox 0.11$.
With this change, the network can better approach fully non-salient regions, since the error for the respective pixels has no impact on the distortion loss.
All other settings, like the training with constrained-random quality maps and weighted MSE loss remain the same to ensure that the compression network remains generalized and does not overfit on a specific task.

\section{Task-Adaptive Quality Map Generation}
\label{sec:task}
\subsection{Concept}
While the compression network itself is independent from a specific task, we propose to apply a task- and content-specific quality map generator.
This network learns a transform to map the input frame $\bm{x}_t$ to the quality map $\bm{m}_t$.
The structure of this system, including the task specific quality map generator and the task network is depicted in Fig.~\ref{fig:lrc_dhvc}.
Due to the parallels with a segmentation task, we apply an architecture inspired by U-Net~\cite{ronneberger2015} as map generator.
An overview of the architecture is shown in Fig.~\ref{fig:masker}.
Our method is solely performed on the encoding device and requires no additional side-information to be sent to the decoder.

The full quality map generator applies four down- and upsampling operations to capture the local relevance of a frame area for the analysis task.
Since the intermediary channel dimension is limited to 16, we keep the network lightweight to reduce the overhead introduced by the quality map generator.
The increase in parameters is below 20k and total multiply-accumulate operations (MACs) increase by only 1 \%.

\subsection{Optimization of Task-Adaptive Quality Map Generator}
In order to train the task-specific quality map generator, it is attached to the neural video compression network and the task network, as shown in Fig.~\ref{fig:lrc_dhvc}.
Both networks are pretrained on their respective loss and their weights remain frozen.
Based on the input frame $\bm{x}_t$ and the generated quality map $\bm{m}_t$, the frame is compressed into the latent representation and the required bit rate is estimated $\bm{\L}_\text{rate}$.
The reconstructed frame $\hat{\bm{x}}_t$ is analyzed by the task network to obtain the predictions $\hat{\bm{P}}$ on the compressed frame.
Following the annotation-free optimization strategy in~\cite{windsheimer2024}, we compare the predictions $\hat{\bm{P}}$ with pseudo ground-truth, the predictions of the task network on the uncompressed video frame.
By using the task loss instead of an unsupervised approximation, like feature-loss approaches, we keep the saliency information in the loss function, which is critical for learning a task-adaptive rate distribution.
The loss for training the quality map generator follows a standard rate-distortion loss:
\begin{equation}
	\bm{\L} = \bm{\L}_\text{rate} + \lambda \cdot \bm{\L}_\text{task}\text{.}
	\label{eq:loss}
\end{equation}

The gradients with respect to the loss for the optimized parameters are backpropagated through the task network and the compression network into the quality map generator.

\section{Experimental Results}
\label{sec:results}
\subsection{Experiments}
\begin{figure}[t]
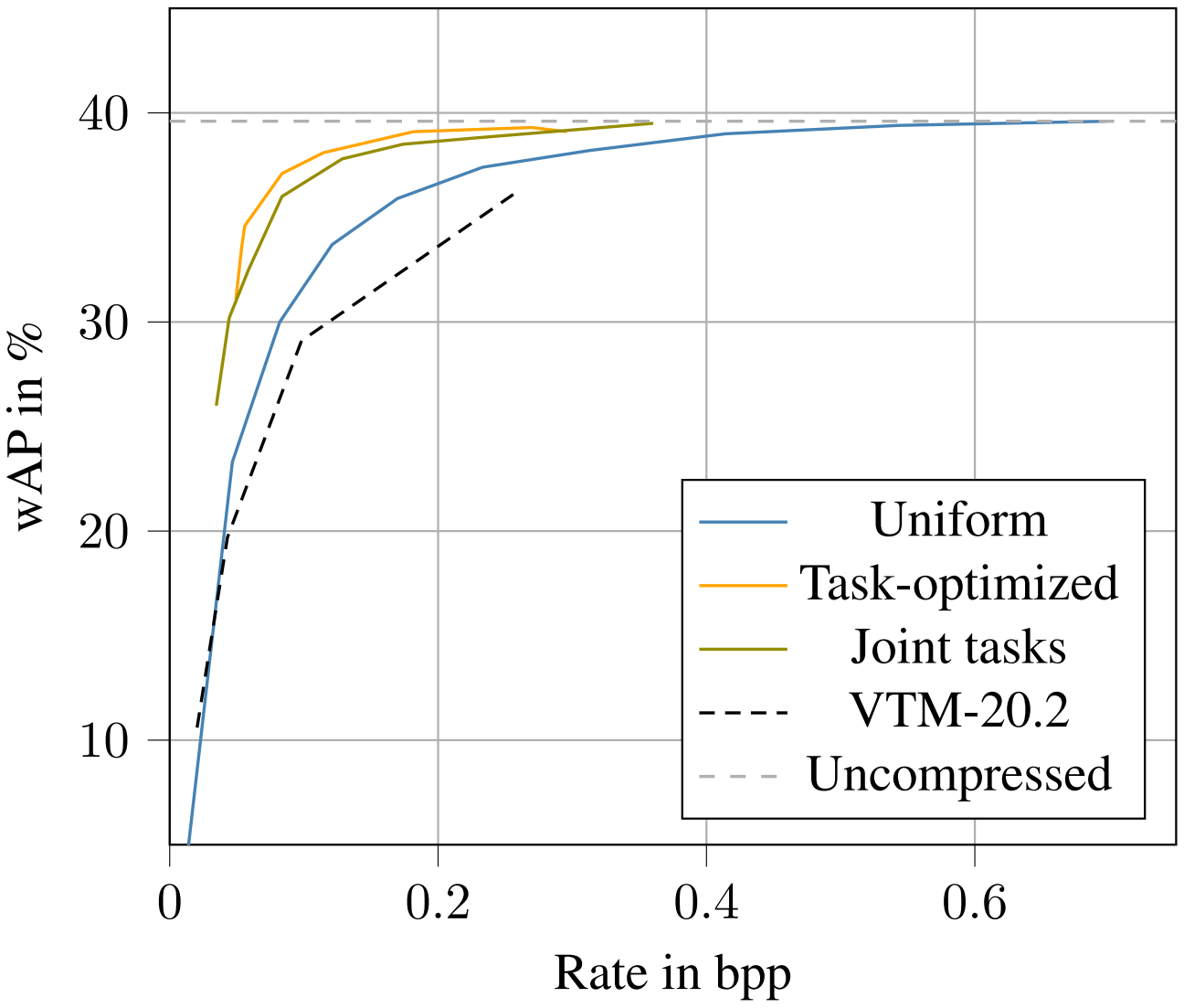

	\centering
	\includestandalone[width=\columnwidth]{img/wap}
	\caption{Rate-task performance for instance segmentation. Dashed gray line indicates performance on uncompressed data.}
	\label{fig:wap}
\end{figure}
We evaluate our approach on the Cityscapes~\cite{cordts2016} dataset with the tasks of instance segmentation and semantic segmentation.
While instance segmentation depends highly on the locality of object instances in the video frame, semantic segmentation is a dense task.
We apply Mask-RCNN~\cite{he2017} for the task of instance segmentation and DeeplabV3+~\cite{chen2018} for semantic segmentation.
To reach the same rate points, we scale the loss of Mask-RCNN by 0.5 and train eight rate points in total with $\lambda \in \lbrack0.125, 0.25, 0.5, 1, 2, 4, 8, 16\rbrack$.
Additionally, we train a set of quality map generators, which are jointly optimized on both tasks simultaneously.
In all cases, batch size is set to 16 with four frames per sequence cropped to 512\texttimes512.

\subsection{Results}
\begin{figure}[t]
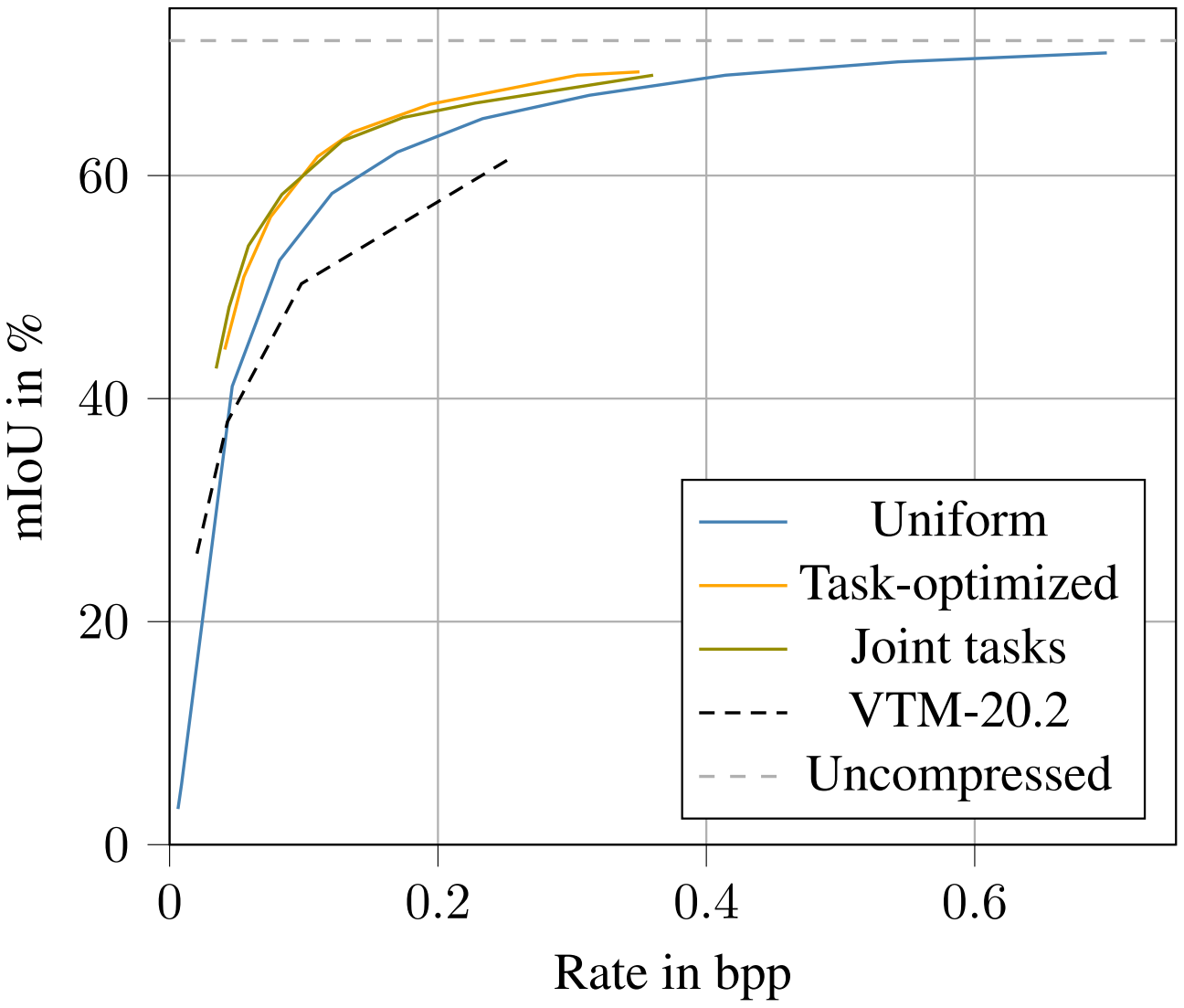

	\centering
	\includestandalone[width=\columnwidth]{img/miou}
	\caption{Rate-task performance for semantic segmentation. Dashed gray line indicates performance on uncompressed data.}
	\label{fig:miou}
\end{figure}
For the evaluation, we measure the task performance in weighted average precision~(wAP) for instance segmentation and mean intersection-over-union~(mIoU) for semantic segmentation.
As comparison, we provide the results for uniform quality map values and the results on the uncompressed data.
For instance segmentation, Fig.~\ref{fig:wap} shows a clear improvement with optimized local rate control over uniform quality maps.
Our method performs significantly better and can reach almost lossless task metrics at about 0.3~bpp.
For uniform quality maps, this state is only reached at bit rates around 0.7~bpp.
Due to the strong locality of object instances in video frames, task-optimized local rate control achieves average bit rate savings of 57.34~\%, see Table~\ref{tab:bd_results}.
\begin{table}
	\centering
	\begin{tabular}{ccc}
		\hline
		Task					&	\begin{tabular}{c}Task-\\optimized\end{tabular}	&	Joint tasks \\
		\hline
		\begin{tabular}{c}Instance Segmentation\\(Mask RCNN)\end{tabular}	&	\bf{-57.34 \%}	&	-46.65 \%	\\
		\hline
		\begin{tabular}{c}Semantic Segmentation\\(DeeplabV3+)\end{tabular}	&	-28.73 \%		&	\bf{-30.18 \%}	\\
		\hline
	\end{tabular}
	\caption{Bjontegaard delta rates for task-optimized local rate control with respect to the task metrics wAP and mIoU compared to uniform quality maps as anchor. Best values are highlighted bold.}
	\label{tab:bd_results}
\end{table}
\begin{figure*}[t]
	\centering
	\begin{subfigure}{0.33\linewidth}
		\centering
		\includegraphics[width=\columnwidth]{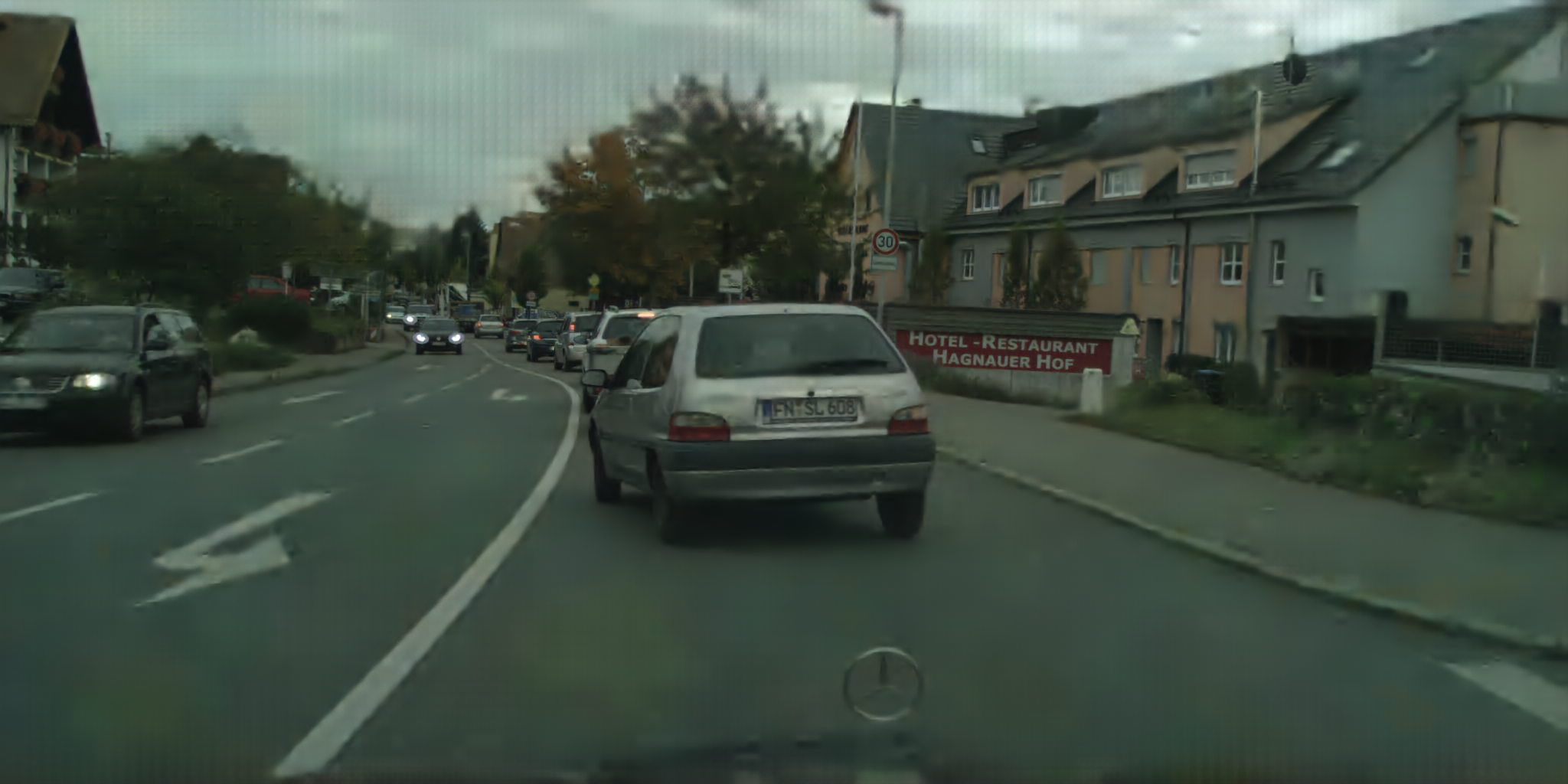}
	\end{subfigure}
	\begin{subfigure}{0.33\linewidth}
		\centering
		\includegraphics[width=\columnwidth]{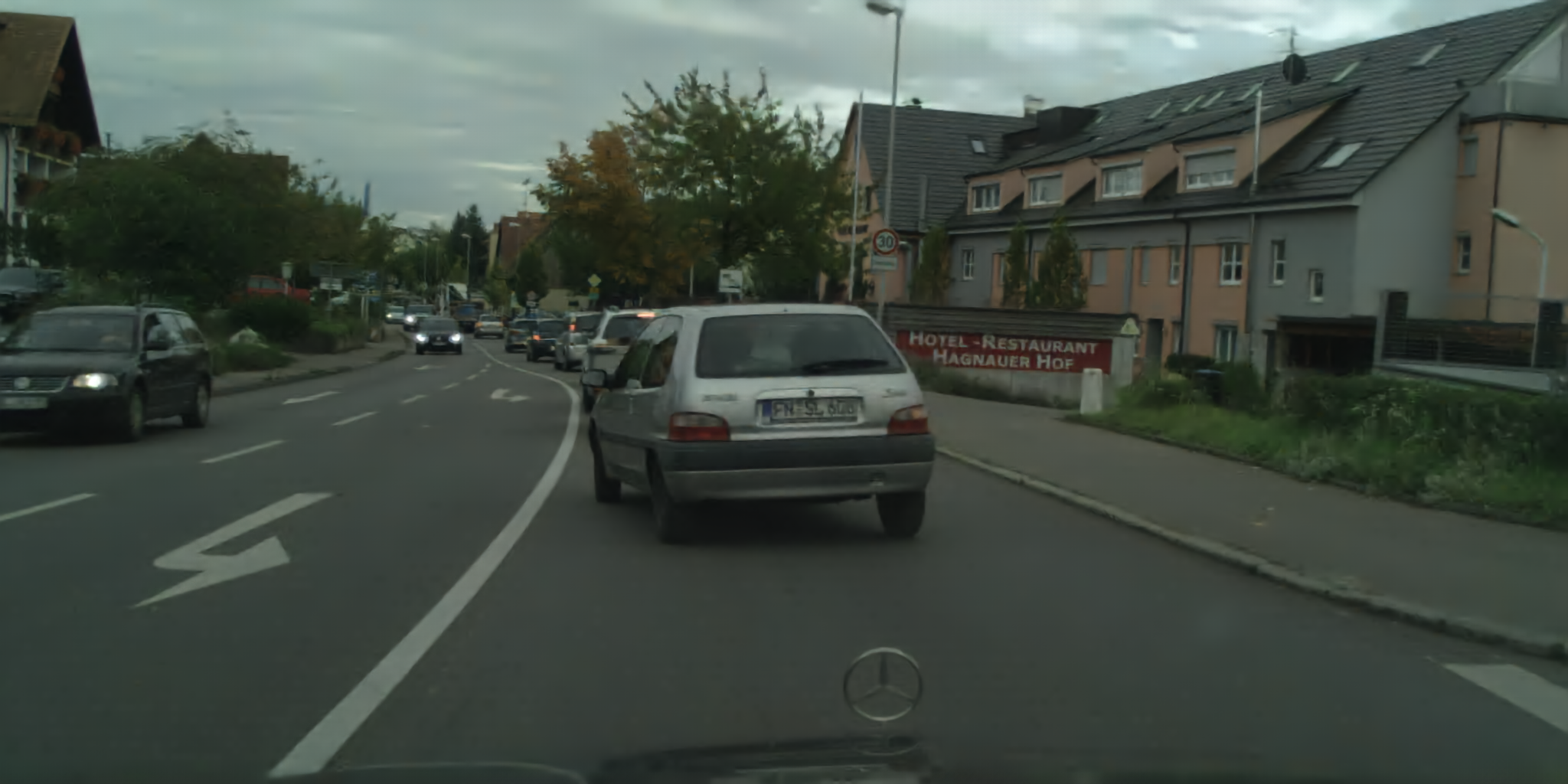}
	\end{subfigure}
	\begin{subfigure}{0.33\linewidth}
		\centering
		\includegraphics[width=\columnwidth]{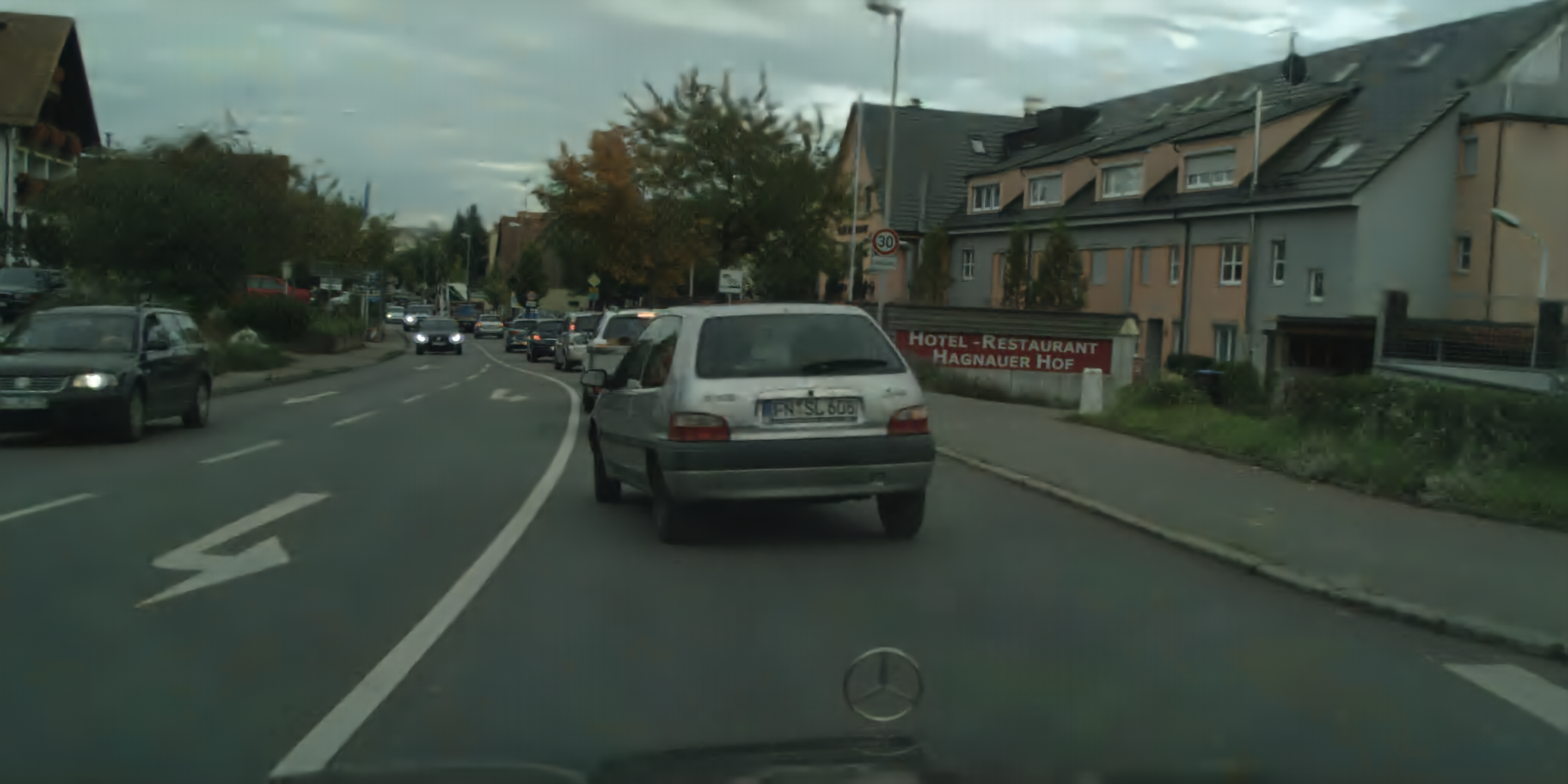}
	\end{subfigure}\\
	\vspace{7pt}
	\begin{subfigure}{0.33\linewidth}
		\centering
		\includegraphics[width=\columnwidth]{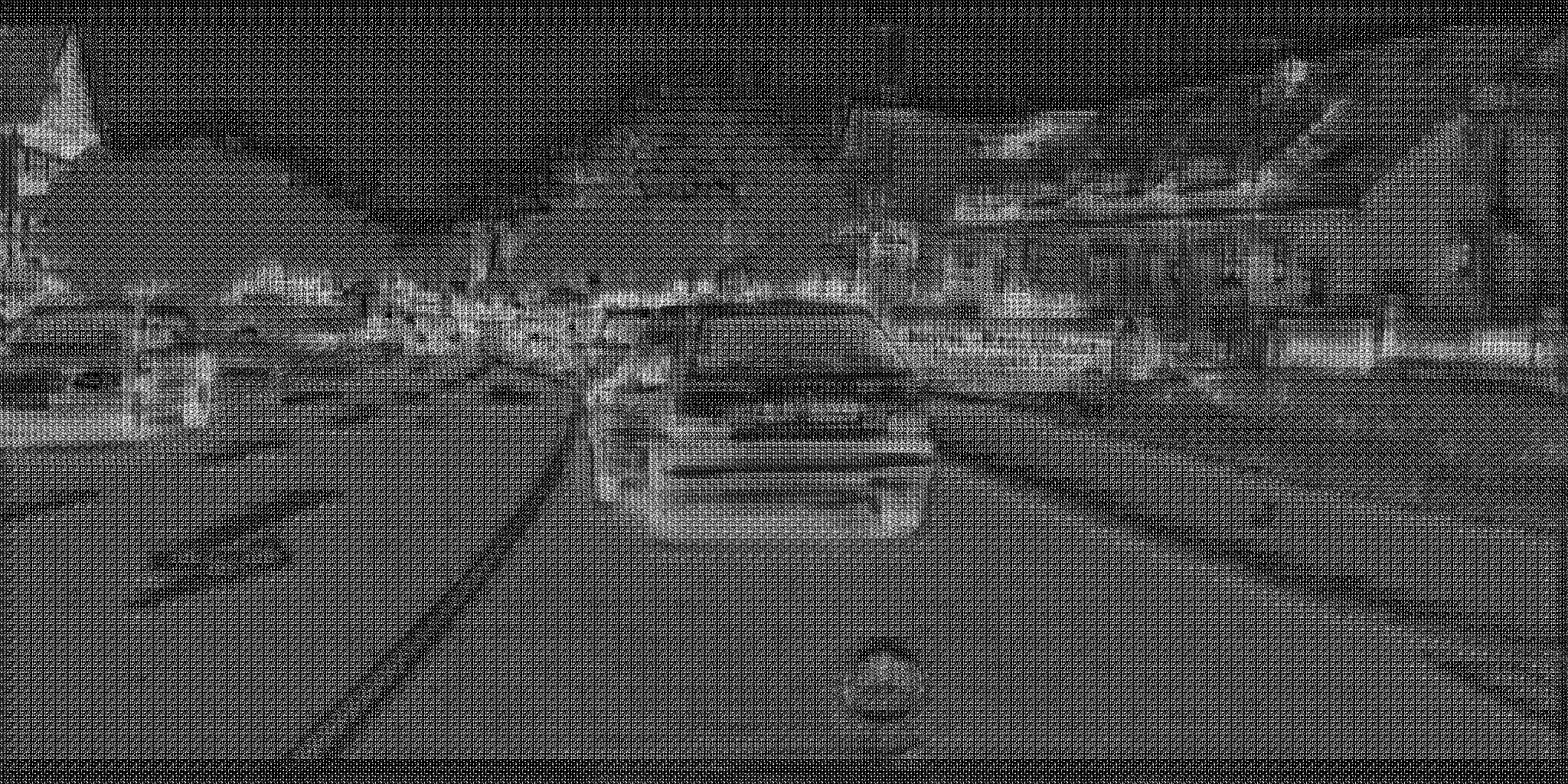}
		\caption{Instance Segmentation\\(MaskRCNN)}
		\label{subfig:maskrcnn}
	\end{subfigure}
	\begin{subfigure}{0.33\linewidth}
		\centering
		\includegraphics[width=\columnwidth]{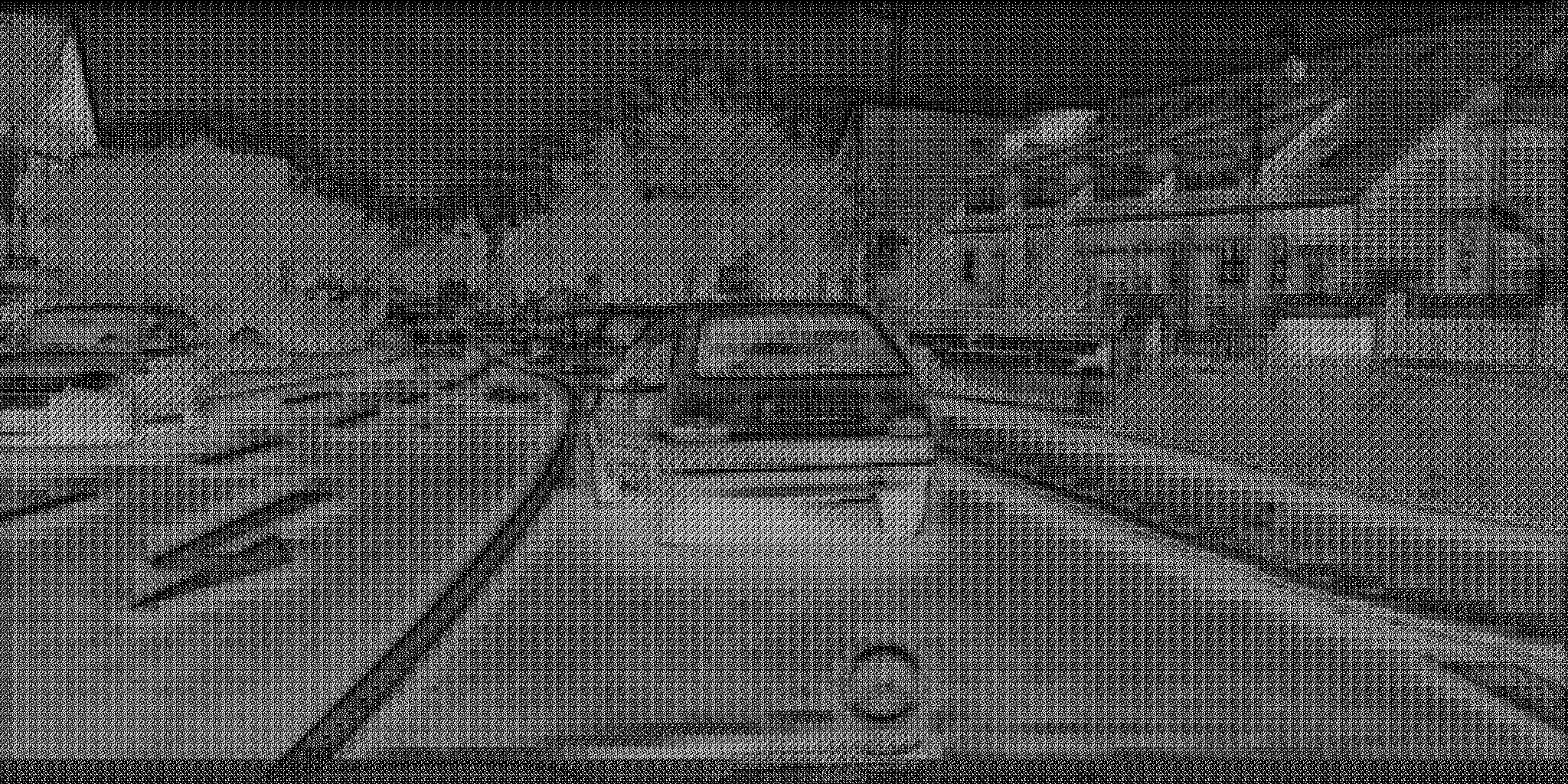}
		\caption{Semantic Segmentation\\(DeeplabV3+)}
		\label{subfig:deeplab}
	\end{subfigure}
	\begin{subfigure}{0.33\linewidth}
		\centering
		\includegraphics[width=\columnwidth]{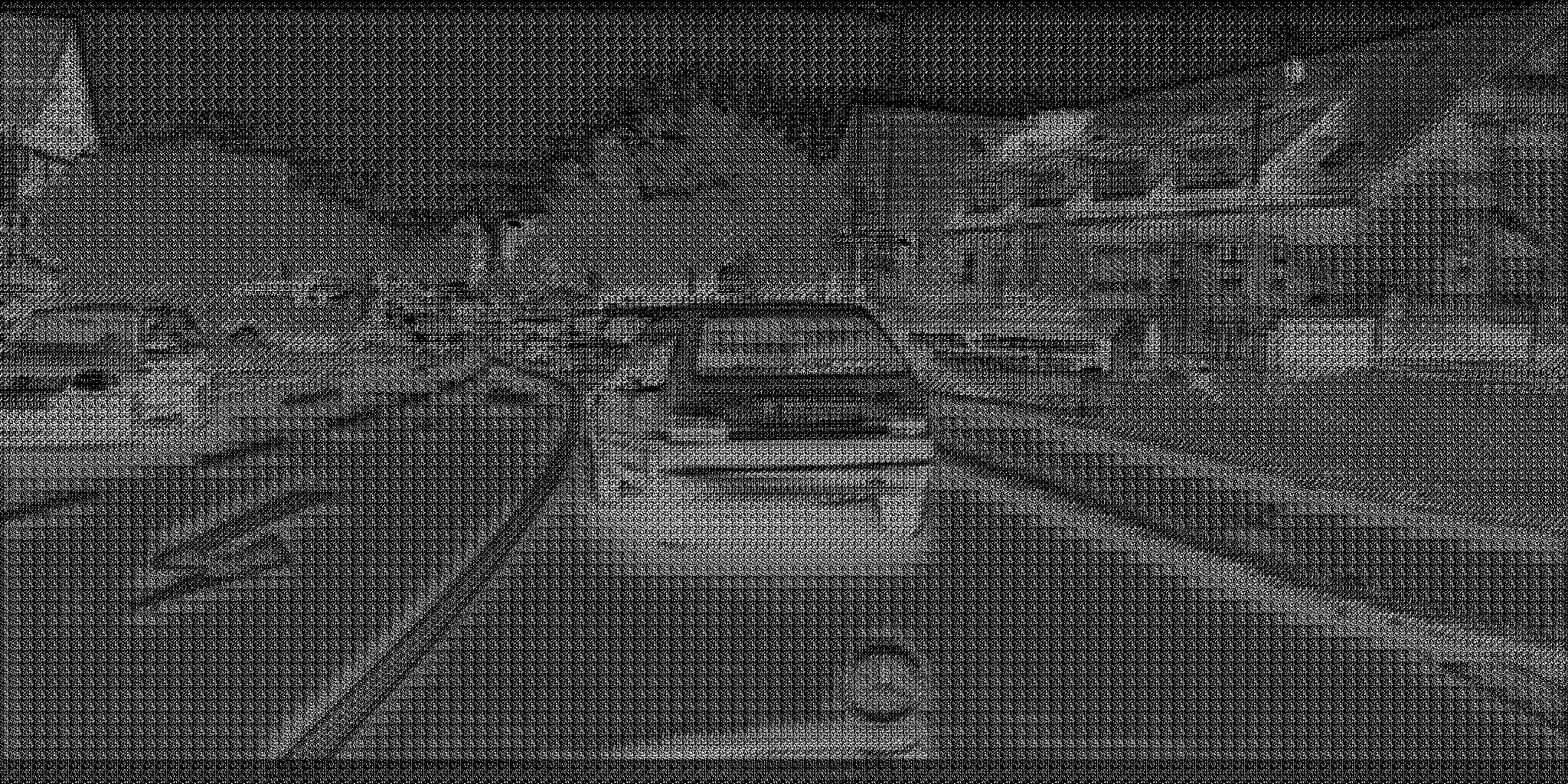}
		\caption{Joint tasks\\(MaskRCNN / DeeplabV3+)}
		\label{subfig:joint}
	\end{subfigure}\\
	\caption{Compressed frames (top) and optimized quality maps (bottom) for exemplary frame \textit{lindau\_000000\_000019.png} at similar bit rates. Brighter values in the quality map lead to correspond to more bit rate spent for the respective area. All quality maps show repeating patterns matching the scale of the different latent representations, ranging from 8\texttimes8 to 64\texttimes64.}
	\label{fig:example}
\end{figure*}
Task-optimized local rate control can also improve the compression efficiency for semantic segmentation.
Due to the dense task, it achieves slightly lower, but still significant rate savings of 28.73~\%.
Figures~\ref{fig:wap} and \ref{fig:miou} show, that a jointly-optimized local rate control achieves similar rate savings on both, instance and semantic segmentation, for the task-specific rate-task trade-off.
While the performance is slightly reduced for instance segmentation, with rate savings of 46.65~\%, the joint optimization can marginally improve the results for semantic segmentation reaching rate savings of 30.18~\%, as shown in Table~\ref{tab:bd_results}.
A closer look at the rate-task curve in Fig.~\ref{fig:miou} shows, that the task-specific optimization excels slightly for higher bit rates, while the joint optimization leads to marginally better semantic segmentation results for lower bit rates.

\subsection{Visual Analysis}
Figure~\ref{fig:example} displays compressed frames and the according quality maps optimized for the different tasks. Brighter values in the quality map correspond to more relevant image regions.
The output in Fig.~\ref{subfig:maskrcnn} optimized for instance segmentation shows slight color artefacts and the quality map clearly focuses on object edges and highly structured areas.
The reconstructed frame for semantic segmentation retains the original color more accurately, see Fig.~\ref{subfig:deeplab}.
The quality map shows that the rate is more equally distributed over the scene.
However, more rate is spent for difficult regions, e.g. the border between car and shadow in the center of the frame.
The results for the joint optimization in Fig.~\ref{subfig:joint} combine characteristics from both individually optimized tasks.

\section{Conclusion}
\label{sec:conclusion}
In this paper, we show that task-optimized local rate control can greatly improve the compression performance of pretrained neural video compression for VCM scenarios.
The compression gains of up to 57~\% can be reached by optimizing only a lightweight task-specific quality map generator, without training the compression network itself on a specific task.
These results prove that local rate control-enabled neural video compression networks can be applied to different VCM tasks and achieve strong coding performance, without overfitting to a specific task.
Furthermore, the same method can be applied to jointly optimize local rate control for multiple tasks on the decoded video and achieve similar rate savings.
This concept paves the way for a standardizable neural video compression standard for VCM which can be tuned towards task-specific saliency characteristics.

\ninept

\bibliographystyle{IEEEbib}
\bibliography{refs}

\end{document}

%% file: img/lrc_dhvc.tex
	\begin{tikzpicture}[
		dataBlob/.style={rectangle, anchor = center},
		Layer/.style={rectangle, draw, anchor=center, minimum width=1cm, minimum height=0.75cm, rounded corners},
		Misc/.style={rectangle, draw, anchor = center, fill=black!20},
		Code/.style={, draw, anchor = center, fill=black!20},
		bg/.style={rectangle, anchor = center, fill=\colorBG, anchor = north west,},
		myArrow/.style={-stealth},
		label/.style={rectangle, anchor = center},
		operator/.style={circle ,draw, anchor = center, minimum size = 0.2cm, inner sep = 0pt},
		dot/.style={circle, fill, minimum size=3pt, inner sep=0pt}
		]
		
		\node (x) [dataBlob] at (0, 0) {$\bm{x}_t$};
		\node (masker) [Layer, draw=blue, fill=blue!20, rounded corners, right of=x, node distance=2.25cm, yshift=-1cm] {$\bm{m}_t$-Generator};
		\node (m) [dataBlob, right of=masker, node distance=1.95cm] {$\bm{m}_t$};
		\node (enc) [trapezium, draw, right of=m, node distance=1.2cm, yshift=0.5cm, rotate=-90, minimum width=2cm, fill=gray!20] {Enc};
		\node (dec) [trapezium, draw, right of=enc, node distance=1.25cm, rotate=90, minimum width=2cm, fill=gray!20] {\rotatebox{180}{Dec}};
		\node (x_hat) [dataBlob, right of=dec, node distance=1.2cm] {$\hat{\bm{x}}_t$};
		\node (task) [Layer, draw=blue, fill=blue!20, rounded corners, right of=x_hat, node distance=1.25cm, minimum width=1.25cm, minimum height=1.25cm] {Task};
		\node (pred) [dataBlob, right of=task, node distance=1.25cm] {$\hat{\bm{P}}$};
		\node (task_loss) [dataBlob, right of=pred, node distance=1.25cm] {$\bm{\L}_{\text{task}}$};

		\draw[myArrow] (x) -- ([yshift=0.5cm] enc.south);
		\draw[myArrow] (x) -- ++(0.75, 0) node[pos=1, dot] {} |- (masker);
		\draw[myArrow] (masker) -- (m);
		\draw[myArrow] (m) -- ([yshift=-0.5cm] enc.south);
		\draw[myArrow, densely dashed] (enc) -- (dec) node[pos=0.5, dot] (dummy_rate) {} node[pos=0.5, above] {$\bm{b}$};
		\draw[myArrow] (dec) -- (x_hat);
		\draw[myArrow] (x_hat) -- (task);
		\draw[myArrow] (task) -- (pred);
		\draw[myArrow] (pred) -- (task_loss);
	 
		\node (rate_loss) [dataBlob, below of=dummy_rate, node distance=1.75cm] {$\bm{\L}_{\text{rate}}$};
		\draw[myArrow, densely dashed] (enc) -| (rate_loss);
		
		\begin{pgfonlayer}{background}
			\node (coder) [rectangle, draw=red, fill=red!20, rounded corners, fit=(enc)(dec), inner sep=7pt] {};
		\end{pgfonlayer}

	\end{tikzpicture}

%% file: img/masker.tex
	\begin{tikzpicture}[
		dataBlob/.style={rectangle, anchor = center},
		Layer/.style={rectangle, draw, anchor=center, minimum width=0.75cm, minimum height=0.75cm, rounded corners},
		Misc/.style={rectangle, draw, anchor = center, fill=black!20},
		Code/.style={, draw, anchor = center, fill=black!20},
		bg/.style={rectangle, anchor = center, fill=\colorBG, anchor = north west,},
		myArrow/.style={-stealth},
		label/.style={rectangle, anchor = center},
		operator/.style={circle ,draw, anchor = center, minimum size = 0.2cm, inner sep = 0pt},
		dot/.style={circle, fill, minimum size=3pt, inner sep=0pt}
		]
		
		\node (x) [dataBlob] at (0, 0) {$\bm{x}_t$};
		\node[label, below of=x, node distance=0.35cm, xshift=0.3cm] {($3\times H\times W$)};
		\node (dc1) [Layer, below of=x, xshift=1.5cm, draw=blue, fill=blue!20] {CNX Block};
		\node (d1) [Layer, below of=dc1, node distance=1.7cm, fill=black!20] {$\downarrow$2};
		\node (dc2) [Layer, below of=d1, node distance=1.2cm, draw=blue, fill=blue!20] {CNX Block};
		\node (dotsl) [dataBlob, below of=dc2, node distance=1.7cm] {...};
		\node (dc5) [Layer, below of=dotsl, draw=blue, fill=blue!20] {CNX Block};
		\node (up4) [Layer, right of=dc5, node distance=3cm, draw=blue, fill=blue!20] {SP-Conv $\uparrow$2};
		\node (dotsr) [dataBlob, right of=dotsl, node distance=3cm] {...};
		\node (up1) [Layer, right of=dc2, node distance=3cm, draw=blue, fill=blue!20] {SP-Conv $\uparrow$2};
		\node (dcout) [Layer, right of=dc1, node distance=3cm, draw=blue, fill=blue!20] {CNX Block};
		\node (sigmoid) [operator, right of=x, node distance=4.5cm, inner sep=1pt] {$\sigma$};
		\node (m) [dataBlob, right of=sigmoid, node distance=1.5cm] {$\bm{m}_t$};
		\node[label, below of=m, node distance=0.35cm, xshift=-0.3cm] {($1\times H\times W$)};
		
		\draw[myArrow] (x) -| (dc1);
		\draw[myArrow] (dc1) -- (d1) node[pos=0.5, dot] (dot1) {};
		\draw[myArrow] (d1) -- (dc2);
		\draw[myArrow] (dc2) -- (dotsl) node[pos=0.5, dot] (dot2) {};
		\draw[myArrow] (dotsl) -- (dc5);
		\draw[myArrow] (dc5) -- ++(0, -1cm) -| (up4) node[pos=0.25, below] {($16\times \frac{H}{16}\times \frac{W}{16}$)};
		
		\node (c2) [operator, right of=dot2, node distance=3cm] {c};
		\node (c1) [operator, right of=dot1, node distance=3cm] {c};
		
		\draw[myArrow] (up4) -- (dotsr);
		\draw[myArrow] (dotsr) -- (c2);
		\draw[myArrow] (dot2) -- (c2) node[pos=0.5, below] {($16\times \frac{H}{2}\times \frac{W}{2}$)};
		\draw[myArrow] (c2) -- (up1);
		\draw[myArrow] (up1) -- (c1);
		\draw[myArrow] (dot1) -- (c1) node[pos=0.5, below] {($16\times H\times W$)};
		\draw[myArrow] (c1) -- (dcout);
		\draw[myArrow] (dcout) -- (sigmoid);
		\draw[myArrow] (sigmoid) -- (m);
		
	\end{tikzpicture}

%% file: img/wap.tex
\begin{tikzpicture}
	
	\definecolor{darkgray176}{RGB}{176,176,176}
	\definecolor{goldenrod}{RGB}{188,189,34}
	\definecolor{orange}{RGB}{255,165,0}
	\definecolor{steelblue}{RGB}{70,130,180}
	\definecolor{turquoise}{RGB}{20,200,150}
	
	\begin{axis}[
		tick align=outside,
		tick pos=left,
		x grid style={darkgray176},
		xlabel={Rate in bpp},
		xmajorgrids,
		xmin=0, xmax=0.75,
		xtick style={color=black},
		y grid style={darkgray176},
		ylabel={wAP in \%},
		ymajorgrids,
		ymin=5, ymax=45,
		ytick style={color=black},
		legend pos={south east}
		]
		\addplot [semithick, steelblue]
		table {%
			0.6984480712890627 39.6 
			0.5431645792643227 39.4 
			0.414357647705078 39.0
			0.3128752665201825 38.2
			0.23320707397460927 37.4
			0.16965500284830734 35.9
			0.12104424743652337 33.7
			0.08200580444335935 30.0
			0.046687452189127614 23.3
			0.008905995686848961 2.1
			0.006263600667317699 0.3
		};
		\addlegendentry{Uniform}
		\addplot [semithick, orange]
		table {%
			0.049319364420572886 31.1
			0.053686811319986955 33.6
			0.05595378723144526 34.6
			0.08371941121419271 37.1
			0.11479232381184906 38.1
			0.18169676513671887 39.1
			0.2698024658203126 39.3
			0.29591636149088524 39.1
		};
		\addlegendentry{Task-optimized}
		\addplot  [semithick, olive]
		table {%
			0.03471678466796876 26.0
			0.04435882161458337 30.2
			0.05875203043619797 32.5
			0.08366614379882811 36.0
			0.12861506551106772 37.8
			0.17386467692057286 38.5
			0.2277766571044920 38.8
			0.3603548797607421 39.5
		};
		\addlegendentry{Joint tasks}
		\addplot [semithick, black, densely dashed]
		table {%
			0.0204132820129394 10.6
			0.0430430569966634 19.7
			0.0982120829264323 29.1
			0.256052832285563 36.1
		};
		\addlegendentry{VTM-20.2}
		\addplot [semithick, darkgray176, dashed]
		table {%
			0 39.6
			0.75 39.6
		};
		\addlegendentry{Uncompressed}
	\end{axis}
	
\end{tikzpicture}

%% file: img/miou.tex
\begin{tikzpicture}
	
	\definecolor{darkgray176}{RGB}{176,176,176}
	\definecolor{goldenrod}{RGB}{188,189,34}
	\definecolor{orange}{RGB}{255,165,0}
	\definecolor{steelblue}{RGB}{70,130,180}
	\definecolor{turquoise}{RGB}{20,200,150}
	
	\begin{axis}[
		tick align=outside,
		tick pos=left,
		x grid style={darkgray176},
		xlabel={Rate in bpp},
		xmajorgrids,
		xmin=0, xmax=0.75,
		xtick style={color=black},
		y grid style={darkgray176},
		ylabel={mIoU in \%},
		ymajorgrids,
		ymin=0, ymax=75,
		ytick style={color=black},
		legend pos={south east}
		]
		\addplot [semithick, steelblue]
		table {%
			0.6984480712890627 71.0 
			0.5431645792643227 70.2
			0.414357647705078 69.0
			0.3128752665201825 67.2
			0.23320707397460927 65.1
			0.16965500284830734 62.1
			0.12104424743652337 58.4
			0.08200580444335935 52.4
			0.046687452189127614 41.1
			0.008905995686848961 5.4
			0.006263600667317699 3.2
		};
		\addlegendentry{Uniform}
		\addplot [semithick, orange]
		table {%
			0.04113893534342448 44.4
			0.05527881469726563 50.9
			0.0753048909505208 56.3
			0.11034463094075518 61.7
			0.13660712585449203 63.9
			0.19435601806640618 66.4
			0.3039545786539713 69.0
			0.3501773549397788 69.3
		};
		\addlegendentry{Task-optimized}
		\addplot  [semithick, olive]
		table {%
			0.03471678466796876 42.7
			0.04435882161458337 48.2
			0.05875203043619797 53.7
			0.08366614379882811 58.3
			0.12861506551106772 63.1
			0.17386467692057286 65.2
			0.2277766571044920 66.5
			0.3603548797607421 69.0
		};
		\addlegendentry{Joint tasks}
		\addplot [semithick, black, densely dashed]
		table {%
			0.0204132820129394 26.1
			0.0430430569966634 37.9
			0.0982120829264323 50.3
			0.256052832285563 61.7
		};
		\addlegendentry{VTM-20.2}
		\addplot [semithick, darkgray176, dashed]
		table {%
			0 72.1
			0.75 72.1
		};
		\addlegendentry{Uncompressed}
	\end{axis}
	
\end{tikzpicture}